\documentclass[11pt,a4paper]{article}
\usepackage[hmargin=24mm,vmargin=24mm,footskip=11mm]{geometry}
\usepackage[utf8]{inputenc}
\usepackage[T1]{fontenc}
\usepackage[english]{babel}
\usepackage{newtxtext,newtxmath} 

\usepackage{indentfirst,titlesec}
\usepackage{booktabs,makecell,adjustbox,float,caption}
\usepackage{xcolor}
\usepackage[pdfusetitle]{hyperref}
\definecolor{urlblue}{HTML}{164F7B}
\hypersetup{colorlinks=true,linkcolor=black,citecolor=black,urlcolor=urlblue,
            bookmarksnumbered=true}
\titleformat{\section}{\large\bfseries}{\thesection.}{0.45em}{}
\titleformat{\subsection}{\normalsize\bfseries}{\thesubsection.}{0.45em}{}
\titlespacing{\section}{0pt}{1.05em}{0.52em}
\titlespacing{\subsection}{0pt}{0.95em}{0.48em}
\title{Synthetic benchmarks for estimating the peak achievable performance of Moore Threads S80 and S70 accelerators}
\author{Gang Yu, M.A. Krivov}
\date{}
\makeatletter
\renewcommand{\maketitle}{%
  \begin{center}
    {\fontsize{16}{19}\selectfont\bfseries \@title\par}
    \vspace{0.95em}
    {\large \@author\par}
    \vspace{0.3em}
    {\normalsize Lomonosov Moscow State University\par}
  \end{center}}
\renewcommand{\@biblabel}[1]{#1.}
\makeatother

\begin{document}
\maketitle

\begingroup
  \renewcommand\thefootnote{}\footnote{%
    This is an English translation, made with GPT-Astra-6.3, of a paper originally
    published in Russian: G.~Yu, M.A.~Krivov, ``Synthetic benchmarks for estimating
    the peak achievable performance of Moore Threads S80 and S70 accelerators'', in
    \textit{Mathematical Modeling and Supercomputer Technologies: Proceedings of the
    XXVI International Conference} (Nizhny Novgorod, 16--18 November 2026), ed. by
    Prof.~D.V.~Balandin, Nizhny Novgorod: Nizhny Novgorod State University Press, 2026,
    pp.~78--82.}%
\endgroup

\begin{quote}
\small
The paper presents preliminary results of the development of a test suite for comprehensive
performance measurements of the MTT~S80 and S70 graphics accelerators from the Chinese
company Moore Threads. The main goal is to achieve near-peak performance, so the tests under
consideration are not aimed at solving any applied problems, but do allow us to assess the
maturity of the compiler, the drivers and the accompanying MUSA ecosystem. The test suite is
divided into several categories covering integer operations, floating-point computations,
atomic operations, trigonometric functions, as well as work with different levels of the
memory hierarchy. Since MUSA has a high degree of compatibility with CUDA, exactly the same
tests were independently carried out for the NVIDIA GeForce~1080~Ti, GeForce~2080~Ti and
GeForce~3090 accelerators. The source code of the tests developed is available in the
project repository \url{https://github.com/msu-graphics-group/moore-threads-benchmark}.

\noindent\textit{Keywords:} GPGPU, MUSA, CUDA, MTT~S80, MTT~S70
\end{quote}

\section{Introduction}

Computing accelerators from a number of Chinese companies, such as Huawei~\cite{ascend},
MetaX, Cambricon, Biren, Lisuan and Iluvatar, are gradually moving from the category of
engineering samples to full-fledged hardware solutions used for artificial intelligence
tasks and, to a slightly lesser extent, in classical high-performance computing. Due to
geopolitical restrictions, the achievements of these companies are practically absent from
the peer-reviewed academic literature, being covered exclusively in marketing materials and
technical reviews.

Unlike the above-mentioned companies, Moore Threads~\cite{musacoder} positions its graphics
accelerators as a mass-market product for the consumer and professional segments. As a
result, researchers have a real opportunity to purchase these devices and use them as an
alternative to solutions from NVIDIA. Our experience shows that at the present stage it is
difficult to consider such a transition from CUDA to MUSA advisable, since, due to a number
of hardware and software limitations, using these devices is somewhat reminiscent of working
with the first CUDA-compatible accelerators from NVIDIA, such as the GeForce~8800~GTX and
Tesla~C1060 (2007–2009).

On the other hand, one cannot but acknowledge the steady increase in the stability of the
MUSA ecosystem, owing to which independent assessments of the applicability of these
accelerators to scientific computing are beginning to be of interest in their own right. Our
project on the development of synthetic tests is aimed at solving this problem and allows us
to assess quantitatively what fraction of peak performance can be achieved in computations
simulating applied problems.

\section{Technical specifications}

\begin{figure}[H]
  \centering
  \includegraphics[width=0.85\linewidth]{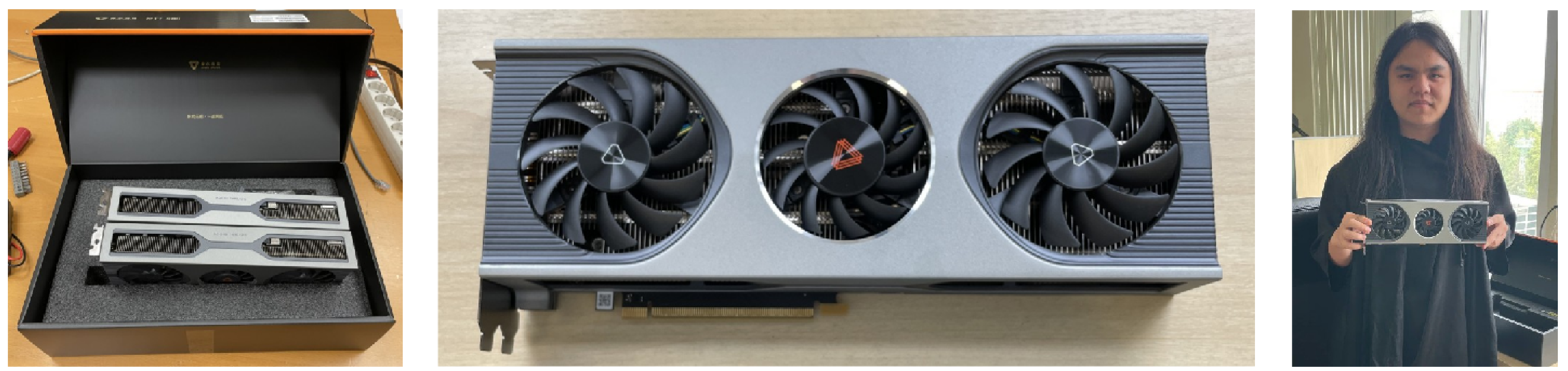}
  \caption{Photographs of the Moore Threads MTT S80 and S70 accelerators used for testing}
  \label{fig:s80-s70}
\end{figure}

The accelerators under consideration have completely identical housings and cooling systems (Fig.~\ref{fig:s80-s70}),
the only difference between them being the auxiliary power connector. The MTT~S70 model is
limited to one 8-pin PCI-SIG connector (up to 150~watts), while the MTT~S80 comes with an
adapter for connecting two such cables (up to 300~watts). Certain technical difficulties may
arise when installing these accelerators, since they are incompatible with many processors
and motherboards. Moreover, the use of the MUSA ecosystem and of the accelerators themselves
as computing devices becomes possible if and only if they operate as part of a computer
based on an Intel CPU and the Ubuntu~24.04 operating system. In our case, an Intel
Core~\mbox{i5-14600K} processor and a motherboard with the Intel~B760 chipset served as the
test system, for which it was additionally necessary to update the UEFI to the latest
version and enable the Resizable BAR option.

Determining the exact technical specifications turned out to be a separate problem, since
different sources give slightly different information. We assume that different chips were
used for the MTT~S70 model, which led to the observed discrepancies. Table~\ref{tab:specs}
presents the data that we managed to obtain and summarize using the musaInfo utility. For
comparison, it also contains the specifications of similar NVIDIA accelerators.

\begin{table}[H]
  \centering
  \caption{Technical specifications of the Moore Threads and NVIDIA accelerators used.\\
           Here and below, the abbreviation GF stands for GeForce}
  \label{tab:specs}
  \small
  \setlength{\tabcolsep}{3pt}
  \begin{adjustbox}{max width=\linewidth}
  \begin{tabular}{@{}lccccc@{}}
    \toprule
     & \textbf{MTT S80} & \textbf{MTT S70} & \textbf{GF 3090} & \textbf{GF 2080 Ti} & \textbf{GF 1080 Ti} \\
    \midrule
    Number of SIMT cores & 4096 & 3584 & 10496 & 4352 & 3584 \\
    \makecell[l]{Base clock frequency, \textit{GHz}\\(core / memory)} & 1.8 / 7 & 1.6 / 7 & 1.4 / 9.75 & 1.35 / 7 & 1.48 / 5.5 \\
    \makecell[l]{Performance, \textit{TFLOPS}\\(FP32 / FP64)} & 14.7 / 0.12 & 11.5 / 0.09 & 29.3 / 0.46 & 11.75 / 0.37 & 10.6 / 0.3 \\
    Memory size and type, \textit{GB} & 16 (GDDR6) & 7 (GDDR6) & 24 (GDDR6X) & 11 (GDDR6) & 11 (GDDR5X) \\
    Memory bandwidth, \textit{GB/s} & 448 & 392 & 936 & 616 & 484 \\
    Interface & PCI-E 5.0 & PCI-E 4.0 & PCI-E 4.0 & PCI-E 3.0 & PCI-E 3.0 \\
    Architecture, year of release & \multicolumn{2}{c}{Chunxiao, 2022} & Ampere, 2020 & Turing, 2018 & Pascal, 2017 \\
    \bottomrule
  \end{tabular}
  \end{adjustbox}
\end{table}

Testing was carried out using the MUSA~4.2.0 and CUDA~13.0 development kits, as well as
driver versions 3.1.0 and 580.126.09, respectively. When working with the Moore Threads
accelerators, we encountered certain technical difficulties, ranging from conflicts with
system libraries to system-wide driver errors after connecting to the computer via ssh. In
the latter case, the system could be restored to working order only after logging into the
graphical environment, and a remote reboot had no effect. It is logical to expect that these
issues will be gradually eliminated in subsequent versions of the driver.

\section{Methodology}

Although the CUDA ecosystem has been developing for almost twenty years, we were unable to
find a test suite suitable for our purposes. The conceptually similar and extremely
well-known SHOC benchmark~\cite{shoc} is no longer being developed, so the conclusions drawn
with its help may turn out to be a consequence of optimization for outdated architectures.
The relatively recent CUDAMicroBench test suite~\cite{cudamicrobench} is aimed at assessing
performance when executing typical computational patterns, such as, for example, multiplying
a matrix by a vector, which constitutes higher-level testing. A similar remark can be made
about the popular Rodinia package~\cite{rodinia}. It must be admitted that there are quite
similar studies, such as~\cite{bari}, on low-level testing of NVIDIA accelerator
architectures, but we were unable to reproduce these results for the MTT~S80 and S70 because
the source code is not publicly available.

The test suite we present follows the ideas of SHOC, but with the option of replacing CUDA
with MUSA or HIP at compile time. In other respects, the tests perform operations of the
same kind repeatedly in exactly the same way, after which the times taken to perform them
are sorted, 10\% is discarded at each end to exclude possible outliers, and the average
value for the remaining 80\% is taken as the test result. In cases where the input data can
have several configurations, the test is run for each of them, after which the best result
is selected. To ensure reproducibility, we also disabled dynamic boosting of the accelerator
core and memory clock frequencies. Depending on the nature of the test, its result can be
expressed using suitable metrics, such as microseconds, GB/s, TFLOP/s, TIntOp/s or simply
op/s.

\section{Results}

This section presents the absolute values of the performance measurements for the MTT~S80
and S70 in comparison with three NVIDIA accelerators released in 2017, 2018 and 2020. It is
important to emphasize that the source code of the tests and kernels used is identical for
their CUDA and MUSA versions.

\subsection{Overhead}

Estimating the cost of a “zero operation”, such as, for example, allocating or copying one
byte, allows us to see clearly how mature the ecosystem accompanying the accelerators is.
Although for most problems such costs are orders of magnitude smaller than the time taken by
the computations themselves, they may turn out to be a separate problem in computations on
multiple accelerators due to the need for small but frequent synchronizations.

\begin{table}[H]
  \centering
  \caption{Overhead of calling the corresponding functions for data of minimum size, \textit{microseconds}}
  \label{tab:overhead}
  \small
  \setlength{\tabcolsep}{8pt}
  \begin{adjustbox}{max width=\linewidth}
  \begin{tabular}{@{}lccccc@{}}
    \toprule
     & \textbf{MTT S80} & \textbf{MTT S70} & \textbf{GF 3090} & \textbf{GF 2080 Ti} & \textbf{GF 1080 Ti} \\
    \midrule
    cudaEventCreate() & 0.53 & 0.57 & 0.14 & 0.14 & 0.19 \\
    cudaEventRecord() & 0.017 & 0.017 & 0.0016 & 0.0015 & 0.0013 \\
    cudaDeviceSynchronize() & 6.8 & 7.4 & 0.57 & 0.59 & 0.59 \\
    cudaMalloc() & 7.8 & 8 & 14.6 & 6 & 14 \\
    cudaMemcpy(), d2d & 18.9 & 18.9 & 2.3 & 2.2 & 1.8 \\
    cudaMemcpy(), h2d & 18.3 & 18.9 & 3.6 & 3.6 & 3.5 \\
    cudaMemcpyAsync(), h2d & 99.1 & 105.9 & 3.6 & 6.3 & 5.8 \\
    \bottomrule
  \end{tabular}
  \end{adjustbox}
\end{table}

The measurements given in Table~\ref{tab:overhead} clearly demonstrate that the cost of a
“zero operation” on Moore Threads cards is almost always 5–10 times as high. The only
exception turned out to be asynchronous copying, which on MTT took even 5–6 times as long as
ordinary synchronous copying.

\subsection{Bandwidth}

A more relevant test is the assessment of bandwidth when copying blocks of different sizes.
It is worth recalling that all five accelerators were installed in turn in one and the same
computer, so the observed differences are not a consequence of any hardware peculiarities of
the system itself.

\begin{table}[H]
  \centering
  \caption{Bandwidth at different levels of the memory hierarchy, \textit{GB/s}}
  \label{tab:bandwidth}
  \small
  \setlength{\tabcolsep}{6pt}
  \begin{adjustbox}{max width=\linewidth}
  \begin{tabular}{@{}lccccc@{}}
    \toprule
     & \textbf{MTT S80} & \textbf{MTT S70} & \textbf{GF 3090} & \textbf{GF 2080 Ti} & \textbf{GF 1080 Ti} \\
    \midrule
    Global, \textit{d2d} & 197.9 & 171.8 & 419.4 & 267.5 & 177.5 \\
    Shared, \textit{read / write}, \(\times 10^{3}\) & 1.5 / 1.2 & 1.1 / 0.95 & 8.6 / 8.7 & 6.5 / 6.6 & 6.2 / 6.6 \\
    Pageable, \textit{h2d / d2h} & 25.6 / 26.3 & 19.1 / 23.4 & 17.8 / 13.7 & 12 / 12.9 & 12.1 / 12.9 \\
    Pinned, \textit{h2d / d2h} & 32.8 / 41.7 & 23.7 / 26.1 & 24 / 26.4 & 13 / 13.2 & 13 / 13.2 \\
    Managed, \textit{h2d / d2h} & 32.8 / 41.3 & 23.7 / 26.1 & 19.9 / 13.9 & 12 / 12.9 & 12.1 / 13 \\
    \bottomrule
  \end{tabular}
  \end{adjustbox}
\end{table}

According to the results in Table~\ref{tab:bandwidth}, the MTT accelerators copy data
several times more slowly. Moreover, the lag is observed both in transfers within the chip
(shared memory) and in accesses to the GDDR6 memory located on the board (global memory).
The differences in bandwidth when exchanging data over the PCI-E interface are explained by
support for different versions of the standard: PCI-E~5.0 for the MTT~S80, PCI-E~4.0 for the
MTT~S70 and GeForce~3090, and PCI-E~3.0 for the GeForce~2080~Ti and GeForce~1080~Ti.

\subsection{Computing power}

The number of computational operations performed per second is the most widespread test,
which is usually used for direct comparison of different computing systems and
architectures. In our case, the kernels were written in such a way that one and the same
operation was performed repeatedly by all threads, but the compiler had no opportunity to
optimize it.

\begin{table}[H]
  \centering
  \caption{Computational performance when working with different basic types.\\
           Each cell gives the measurements for operations of the ADD / MAD type, \textit{GFLOPS and GIntOps}}
  \label{tab:arithmetic}
  \small
  \setlength{\tabcolsep}{6pt}
  \begin{adjustbox}{max width=\linewidth}
  \begin{tabular}{@{}lccccc@{}}
    \toprule
     & \textbf{MTT S80} & \textbf{MTT S70} & \textbf{GF 3090} & \textbf{GF 2080 Ti} & \textbf{GF 1080 Ti} \\
    \midrule
    FP64 & 114.5 / 114.6 & 89 / 89.1 & 234.1 / 468.1 & 175.1 / 350.3 & 216.8 / 433.7 \\
    FP32, \(\times 10^{3}\) & 5.6 / 11.3 & 4.4 / 8.8 & 15.9 / 30.1 & 6.6 / 13.3 & 6.5 / 12.5 \\
    FP16, \(\times 10^{3}\) & 5.6 / 11.2 & 4.3 / 8.7 & 16.7 / 33 & 11.7 / 22.5 & 0.1 / 0.2 \\
    FP16x2, \(\times 10^{3}\) & 5.4 / 10.8 & 4.2 / 8.4 & 17.8 / 35.5 & 13.3 / 26.4 & 0.1 / 0.2 \\
    INT32, \(\times 10^{3}\) & 1.6 / 2.3 & 1.2 / 1.8 & 8.6 / 24.2 & 6.5 / 18.5 & 6.6 / 5 \\
    UINT32, \(\times 10^{3}\) & 1.6 / 2.3 & 1.2 / 1.8 & 8.6 / 24.2 & 6.5 / 18.2 & 6.7 / 5 \\
    \bottomrule
  \end{tabular}
  \end{adjustbox}
\end{table}

An interesting observation about the MTT architecture that can be made from
Table~\ref{tab:arithmetic} is the absence of a speedup when going from ADD to MAD operations
in double-precision computations. Some sources suggested that these accelerators do not
support double precision at all, but our tests showed that this is not the case. It is worth
noting separately that half precision demonstrates exactly the same performance as single
precision.

\subsection{Atomic operations}

Many algorithms require barrier synchronizations or frequent interactions between individual
threads, which are most easily arranged using atomic operations. Unfortunately, not all
architectures provide an efficient hardware implementation of these operations, so we
carried out the corresponding tests for the Moore Threads accelerators.

\begin{table}[H]
  \centering
  \caption{Performance when executing atomic operations for the UINT32 type.\\
           Each cell gives the measurements for global / shared memory, \textit{GOp/s}}
  \label{tab:atomics}
  \small
  \setlength{\tabcolsep}{5pt}
  \begin{adjustbox}{max width=\linewidth}
  \begin{tabular}{@{}lccccc@{}}
    \toprule
     & \textbf{MTT S80} & \textbf{MTT S70} & \textbf{GF 3090} & \textbf{GF 2080 Ti} & \textbf{GF 1080 Ti} \\
    \midrule
    & \multicolumn{5}{c}{\textit{each thread accesses a unique address}} \\
    \cmidrule(l){2-6}
    Add & error / 187.2 & error / 145.6 & 284.8 / 2.1\(\times 10^{3}\) & 209.9 / 1.7\(\times 10^{3}\) & 79.1 / 1.7\(\times 10^{3}\) \\
    Exchange & 24 / 187.3 & 21.4 / 145.6 & 276.8 / 2.1\(\times 10^{3}\) & 210.4 / 1.7\(\times 10^{3}\) & 79.1 / 1.7\(\times 10^{3}\) \\
    CAS & 8.9 / 184 & 7.9 / 143 & 122.7 / 1.9\(\times 10^{3}\) & 101 / 835.1 & 38.7 / 857.7 \\
    \midrule
    & \multicolumn{5}{c}{\textit{all threads of the block access one and the same address}} \\
    \cmidrule(l){2-6}
    Add & 1.7 / 38.1 & 1.5 / 29.7 & 30.6 / 139 & 24.3 / 52.4 & 27.1 / 53 \\
    Exchange & 1.7 / 38.1 & 1.5 / 29.7 & 30.1 / 134 & 24.3 / 52.4 & 27.2 / 53.8 \\
    CAS & 1.7 / 38.1 & 1.5 / 29.7 & 28.3 / 65.4 & 24.1 / 26.1 & 27.4 / 53.6 \\
    \bottomrule
  \end{tabular}
  \end{adjustbox}
\end{table}

Despite comparable computing power, the MTT accelerators perform atomic operations tens of
times more slowly (Table~\ref{tab:atomics}), which makes additional optimization of the
kernels for these accelerators necessary. For example, any reduction that is usually
implemented on NVIDIA cards using atomic operations will require a return to the classical
scheme with the allocation of a buffer and the launch of several kernels.

\subsection{Special functions}

Some classes of problems require trigonometric operations, which can be performed both in
hardware thanks to the SFU and by means of software emulation. Our tests assess the
performance of precisely the first variant, which corresponds to cases where the speed of
computation is more important than accuracy.

\begin{table}[H]
  \centering
  \caption{Performance of the basic special functions in single precision, \textit{GOp/s}}
  \label{tab:functions}
  \small
  \setlength{\tabcolsep}{10pt}
  \begin{adjustbox}{max width=\linewidth}
  \begin{tabular}{@{}lccccc@{}}
    \toprule
     & \textbf{MTT S80} & \textbf{MTT S70} & \textbf{GF 3090} & \textbf{GF 2080 Ti} & \textbf{GF 1080 Ti} \\
    \midrule
    sin() & 153.2 & 119.2 & 2.2\(\times 10^{3}\) & 1.7\(\times 10^{3}\) & 1.7\(\times 10^{3}\) \\
    cos() & 153.3 & 119.1 & 2.2\(\times 10^{3}\) & 1.7\(\times 10^{3}\) & 1.7\(\times 10^{3}\) \\
    exp() & 350.8 & 270.5 & 2.1\(\times 10^{3}\) & 1.5\(\times 10^{3}\) & 1.1\(\times 10^{3}\) \\
    log() & 455.5 & 354.2 & 2.2\(\times 10^{3}\) & 1.6\(\times 10^{3}\) & 1.5\(\times 10^{3}\) \\
    \bottomrule
  \end{tabular}
  \end{adjustbox}
\end{table}

Just as in the case of atomic operations, special functions are computed an order of
magnitude more slowly on the MTT accelerators (see Table~\ref{tab:functions}) than on their
NVIDIA counterparts. Another difference turned out to be the dependence of the speed on the
type of function. Thus, for example, a call to the sine function takes three times as long
as a call to the logarithm function.

\renewcommand{\refname}{References}

\end{document}